%% file: main.tex
\documentclass[twocolumn,a4paper,10pt]{quantumarticle}
\pdfoutput=1
\input{preamble}

\newcommand{\namegamma}{scaling factor}
\newcommand{\Namegamma}{Scaling factor}

\begin{document}

\input{sections/00_title_abstract}

\maketitle

\input{sections/01_introduction}
\input{sections/02_pce}
\input{sections/03_representability}
\input{sections/03b_encoding_factor}
\input{sections/03c_compression}
\input{sections/03d_qubit_compression}
\input{sections/07_acknowledgments}

\bibliography{references}

\onecolumn
\appendix
\input{sections/A_pauli_algebra}

\end{document}

%% file: preamble.tex
\usepackage{amsmath,amssymb,amsfonts,amsthm}
\usepackage{graphicx}
\usepackage[english]{babel}
\usepackage{algpseudocode}
\usepackage{multirow}
\usepackage{booktabs}
\usepackage{array}
\makeatletter
\def\rvpce@arraymacros{\@array\@tabular\@tabarray\array\endarray\endtabular
  \@mkpream\@classx\@arrayacol\@tabacol\insert@column\@arraycr\@xarraycr
  \@xargarraycr\@yargarraycr}
\def\rvpce@save#1{\expandafter\let\csname rvpce@saved\string#1\endcsname#1}
\def\rvpce@restore#1{\expandafter\let\expandafter#1\csname rvpce@saved\string#1\endcsname}
\expandafter\@tfor\expandafter\rvpce@m\expandafter:\expandafter=\rvpce@arraymacros\do{\expandafter\rvpce@save\rvpce@m}
\AddToHook{begindocument/end}{%
  \expandafter\@tfor\expandafter\rvpce@m\expandafter:\expandafter=\rvpce@arraymacros\do{\expandafter\rvpce@restore\rvpce@m}%
  \let\@@array\@array
  \expandafter\let\csname endtabular*\endcsname\endtabular}
\makeatother
\usepackage{xcolor}
\usepackage{tikz}
\usetikzlibrary{quantikz2}
\usepackage[numbers,sort&compress]{natbib}
\usepackage{hyperref}
\theoremstyle{plain}
\newtheorem{theorem}{Theorem}
\newtheorem{proposition}{Proposition}

\newtheorem{corollary}{Corollary}
\theoremstyle{definition}
\newtheorem{definition}{Definition}
\theoremstyle{remark}

\newcommand{\id}{\openone}
\newcommand{\ev}[1]{\langle #1\rangle}
\newcommand{\tr}{\operatorname{Tr}}
\newcommand{\sgn}{\operatorname{sgn}}
\newcommand{\gstar}{\gamma^{\star}}
\newcommand{\gmax}{\gamma_{\max}}

\newcommand{\Wset}{\mathcal{W}}
\newcommand{\D}{\mathcal{D}}
\newcommand{\Pn}{\mathcal{P}_n}

\newcounter{myalgorithm}


%% file: sections/00_title_abstract.tex
\author{Jacobo Pad\'in-Mart\'inez}
\affiliation{HPC \& Quantum SBU - FSAS Technologies\newline
\href{mailto:jacobo.padinmartinez@fujitsu.com}{jacobo.padinmartinez@fujitsu.com}}

\title{Qubit-Efficient Continuous Optimization with Pauli Correlation Encoding: No Free Lunch for Qubit Compression}

\begin{abstract}
Pauli Correlation Encoding (PCE) encodes the variables of an optimization problem in the
expectation values of Pauli strings, so that the number of qubits scales sublinearly with the number of
variables. Since these
expectation values are real numbers in $[-1,1]$, a natural question is whether PCE can also solve
real-variable optimization problems. We show that the direct encoding $x_i=\ev{\Pi_i}$ cannot reach every point of the solution space
$[-1,1]^m$: uncertainty relations and product relations among the strings forbid part of it. Encoding
the variables as $\ev{\Pi_i}=\gamma x_i$ with a \namegamma{} $\gamma\leq1$ restores the whole solution
space. We establish the conditions that $\gamma$ must
satisfy and compute it for different families of Pauli strings. From these results we prove that a
\namegamma{} $\gamma<1$ is necessary not only to reach the whole solution space, but also to keep the
sublinear scaling of PCE: $\gamma=1$ is only possible with at least one qubit per variable.
\end{abstract}

%% file: sections/01_introduction.tex
\section{Introduction}
\label{sec_intro}

Variational quantum algorithms~\citep{cerezo_variational_2021} are the leading candidates for
optimization on noisy intermediate-scale quantum (NISQ) devices~\citep{preskill_nisq_2018,abbas_challenges_2024}.
The best known of them, the Quantum Approximate Optimization Algorithm (QAOA)~\citep{farhi_quantum_2014},
encodes each binary variable of a QUBO or Ising model~\citep{lucas_ising_2014,glover_qubo_2022} in one
qubit, so the number of qubits grows linearly with the size of the problem: a problem with 100 variables
needs 100 qubits. Continuous variables are even more expensive, since each of them must first be
discretized into a fixed-point binary expansion, and every bit of precision takes one more
qubit~\citep{chang_polynomial_2019,borle_least_squares_2019}. On current hardware this linear
scaling is a hard limit. QAOA experiments on superconducting processors have reached around one hundred
qubits~\citep{pelofske_qaoa_2024,montanez_lrqaoa_2025}, and at that size noise already degrades the
result severely, so problems with more than about a hundred variables remain out of reach.

Pauli Correlation Encoding (PCE)~\citep{sciorilli_towards_2025} breaks this linear relation. Instead of
assigning each variable to the computational basis states of one qubit, it assigns it to the
expectation value of a Pauli string, and reads the binary variable off as the sign of this value. Since
$n$ qubits support $3\binom{n}{k}$ strings with $k$ non-identity factors of the same type,
$m=\mathcal{O}(n^k)$ variables are encoded in $n$ qubits, and the number of qubits grows only sublinearly
with the number of variables, as $\mathcal{O}(m^{1/k})$: with two-body strings, 100 variables fit in 9
qubits. The loss is evaluated classically from the measured expectation values, so it is not restricted
to a quadratic cost Hamiltonian. PCE has solved MaxCut instances with 2000 vertices on 17 trapped-ion
qubits~\citep{sciorilli_towards_2025}, and it has since been applied to the LABS problem, portfolio
optimization, the travelling salesman problem and other combinatorial
problems~\citep{sciorilli_labs_2025,soloviev_large-scale_2026,yoshioka_power_2026,docarmo_warm_2025,friedhoff_mrna_2026,alonso_benchmark_2026}.
Section~\ref{sec_pce} describes the method in detail.

In a previous work~\citep{padin_pbpce_2026} we applied PCE to a problem with constraints
and observed that the constraints are hard to satisfy, especially as the number of variables grows. The
reason is that the expectation values take continuous values: during training the sign is replaced by
$\tanh(\alpha\ev{\Pi_i})$, and the optimizer can get trapped in local minima in the linear region of the
$\tanh$, at real-valued configurations that do not correspond to feasible binary solutions. This raises a
natural question: can PCE solve real-variable problems by using the expectation values directly as the
variables?

An initial study in this direction was carried out by Soloviev and
Adhikari~\citep{soloviev_continuous_2026}, who used the expectation values themselves as real variables
to learn classical correlations. In this work we study which conditions must be met for PCE to be able
to find every solution of a real-variable problem. The expectation values of a set of Pauli strings are
not independent numbers: uncertainty relations, commutation and product relations constrain them
jointly. If the optimum lies at a point that no quantum state produces, no circuit and no optimizer can
find it.

We have studied how the choice of the Pauli strings affects the region of the solution
space that can be reached, and how to guarantee that the whole solution space can be reached. Our main
results are the following:
\begin{itemize}
    \item \textbf{The domain is not fully accessible.} Depending on the choice of strings, the direct
    encoding $x_i=\ev{\Pi_i}$ cannot represent every point of the hypercube $[-1,1]^m$. The bahavour of 
    anticommuting pairs of
    strings is restricted by the uncertainty principle, and commuting strings that depend on each other
    forbid half of the vertices of the hypercube for every product relation among them. The $k$-body
    strings of the PCE in \cite{sciorilli_towards_2025} suffer from both limitations (Sec.~\ref{sec_representability}).
    \item \textbf{Full reachability and qubit compression exclude each other.} The whole hypercube is attainable
    if and only if the strings commute pairwise and are independent, and such a family has at most one
    string per qubit. Covering the whole domain therefore requires $n\geq m$: it means giving up the
    compression of PCE and returning to the linear scaling of QAOA (Sec.~\ref{sec_qubit_compression}).
    \item \textbf{Rescaling the variables restores the whole domain.} Encoding each variable as
    $\ev{\Pi_i}=\gamma x_i$ with $\gamma\leq1$, the expectation values only need to cover the reduced
    hypercube $[-\gamma,\gamma]^m$, and no solution is lost. The factor $\gamma=1/m$ works for any strings,
    at a measurement cost that grows as $m^2$. The largest admissible factor $\gstar$ is the half-side of
    the largest centred hypercube inscribed in the joint numerical range of the strings; it is fixed by
    the vertices of the hypercube. We determine $\gstar$ analytically in three cases: $\gstar=1/\sqrt{m}$ 
    for anticommuting strings,
    $\gstar=1$ for independent commuting strings, and $1/m\leq\gstar\leq1-2/m$ for dependent commuting
    strings (Secs.~\ref{sec_encoding_factor} and~\ref{sec_compression}).
\end{itemize}

The paper is organized as follows. Section~\ref{sec_pce} reviews PCE, shows that its
variables are inherently real, derives the constraints that commutation and uncertainty relations impose
on the expectation values, and shows that every solution can be reached by introducing a \namegamma{}.
Section~\ref{sec_encoding_factor} establishes the conditions that the \namegamma{} $\gamma$ must
satisfy and gives it a geometric meaning. Section~\ref{sec_compression} computes the \namegamma{} $\gamma$ for
three families of Pauli strings: anticommuting, independent commuting and dependent commuting strings.
Section~\ref{sec_qubit_compression} proves
that qubit compression requires rescaling the variables. Appendix~\ref{app_pauli_commutation} derives
the commutation relations of Pauli strings.

%% file: sections/02_pce.tex
\section{The problem with real variables in Pauli Correlation Encoding}
\label{sec_pce}
\label{sec_representability}

In this section we review PCE, show that its variables are inherently real, and study
which points of the hypercube $[-1,1]^m$ the direct encoding $x_i=\ev{\Pi_i}$ can represent.

\subsection{PCE in binary optimization}
\label{subsec_binary_pce}

PCE~\citep{sciorilli_towards_2025} encodes $m$ binary variables into the signs of the expectation
values of $m$ Pauli strings $\Pi_1,\dots,\Pi_m$ acting on $n$ qubits,
\begin{equation}
    x_i=\sgn\ev{\Pi_i},\qquad \ev{\Pi_i}=\bra{\Psi(\boldsymbol{\theta})}\Pi_i\ket{\Psi(\boldsymbol{\theta})},
    \label{eq_pce_sign}
\end{equation}
where $\ket{\Psi(\boldsymbol{\theta})}$ is prepared by a parametrized circuit. The strings are
usually taken as permutations of $X^{\otimes k}\otimes\id^{\otimes n-k}$,
$Y^{\otimes k}\otimes\id^{\otimes n-k}$ and $Z^{\otimes k}\otimes\id^{\otimes n-k}$, which gives
$3\binom{n}{k}$ strings of order $k$, so that $m=\mathcal{O}(n^k)$ variables are encoded in $n$
qubits. Since the sign function is discontinuous, it is replaced during training by a smooth approximation,
and the loss of a problem with objective $f$ becomes
\begin{equation}
    L_\alpha(\boldsymbol{\theta})=f\!\left(\tanh(\alpha\ev{\Pi_1}),\dots,\tanh(\alpha\ev{\Pi_m})\right)
    \label{eq_pce_loss}
\end{equation}
(plus, optionally, a regularization term), where $\alpha$ is the binarization parameter; the original
work suggests $\alpha\approx n^{\lfloor k/2\rfloor}$. The loss is evaluated classically, so $f$ is not
restricted to a quadratic form. After convergence the solution is read off with
Eq.~\eqref{eq_pce_sign}.

\subsection{The variables in PCE are inherently real}
\label{subsec_pbpce}

Because of the relaxation in Eq.~\eqref{eq_pce_loss}, PCE does not work with binary variables
during training: the quantities that enter the loss, $\tanh(\alpha\ev{\Pi_i})$, take any value in the
real domain $[-1,1]$, and the sign is only taken at readout. In Ref.~\citep{padin_pbpce_2026} we
observed this in a budget-constrained MinCut with a quadratic penalty: the optimizer reduced the penalty
to zero with real-valued configurations in the linear region of the $\tanh$, whose signs then gave
bitstrings that violate the constraint. The variables of PCE are therefore real, and binarization is an
extra step imposed on them.
In fact, the computation of the loss in PCE is entirely classical, since it is evaluated
from the measured expectation values. Although
the binary version uses the $\tanh$, nothing prevents us from generalizing PCE to a loss
\begin{equation}
    L(\boldsymbol{\theta})=f\big(\varphi(\ev{\Pi_1}),\dots,\varphi(\ev{\Pi_m})\big),
    \label{eq_pce_general_loss}
\end{equation}
with any function $\varphi$ of the expectation values. Binary PCE corresponds to
$\varphi(\ev{\Pi_i})=\tanh(\alpha\ev{\Pi_i})$, while for a real-variable problem with variables in
$[-1,1]$ we can simply take $\varphi(\ev{\Pi_i})=\ev{\Pi_i}$.

%% file: sections/03_representability.tex

\subsection{Commutation and uncertainty relations}
\label{subsec_uncertainty}
\label{subsec_signs}

Throughout the text, $\Pn$ denotes the $4^n-1$ non-trivial Pauli strings on $n$ qubits. Every
$P\in\Pn$ is Hermitian, satisfies $P^2=\id$ and $\tr P=0$, and $\tr(PQ)=2^n\delta_{PQ}$ for
$P,Q\in\Pn$, so $\ev{P}\in[-1,1]$ and the variance of $P$ is $\Delta P^2=1-\ev{P}^2$.

Two Pauli strings $P,Q\in\Pn$ can only commute or anticommute, and their product is,
up to a phase, another Pauli string $R$ (the derivation is given in
Appendix~\ref{app_pauli_commutation}). The two cases constrain their expectation values very
differently:
\begin{itemize}
    \item \textbf{The strings anticommute.} Their product is $PQ=\pm iR$, an
    anti-Hermitian operator, so $[P,Q]=2PQ=\pm2iR$. The Robertson
    relation~\citep{robertson_uncertainty_1929}, $\Delta P\,\Delta Q\geq\frac12|\ev{[P,Q]}|$, then
    correlates the three expectation values,
    \begin{equation}
        \sqrt{1-\ev{P}^2}\,\sqrt{1-\ev{Q}^2}\;\geq\;|\ev{R}| ,
        \label{eq_robertson}
    \end{equation}
    so if $|\ev{R}|=1$ then $\ev{P}=\ev{Q}=0$, and the corners of the cube $[-1,1]^3$ cannot be
    attained.
    \item \textbf{The strings commute.} The commutator vanishes, and so does the
    right-hand side of the Robertson relation: the absolute values of the expectation values are not
    mutually constrained, since there is a joint eigenbasis in which all of them equal $\pm1$.
\end{itemize}

The uncertainty principle only restricts the squares of the expectation values, but this
does not mean that every point of the solution space $[-1,1]^m$ can be reached by commuting strings.
We give a counterexample.
Consider the three strings $\{IXX,IYY,IZZ\}$. They commute pairwise, and
there exists a joint eigenbasis $\{\ket{\lambda}\}$ that diagonalizes the three of them at once:
\begin{equation}
\begin{gathered}
    IXX\ket{\lambda}=x_1\ket{\lambda},\qquad IYY\ket{\lambda}=x_2\ket{\lambda},\\
    IZZ\ket{\lambda}=x_3\ket{\lambda},
\end{gathered}
    \label{eq_joint_eigenbasis}
\end{equation}
with joint eigenvalues $x_1,x_2,x_3\in\{-1,1\}$. On the other hand, since $XY=iZ$ gives $XYZ=i\id$,
their product is
\begin{equation}
    IXX\cdot IYY\cdot IZZ=\id\otimes(XYZ)\otimes(XYZ)=i^2\,\id=-\id .
    \label{eq_product_relation}
\end{equation}
Applying this product to a joint eigenstate and using Eq.~\eqref{eq_joint_eigenbasis},
\begin{equation}
    (IXX\cdot IYY\cdot IZZ)\ket{\lambda}=x_1x_2x_3\ket{\lambda}=-\ket{\lambda},
\end{equation}
so every joint eigenstate has $x_1x_2x_3=-1$: an odd number of the three eigenvalues equals $-1$. The
vertex $(1,1,1)$, together with $(1,-1,-1)$, $(-1,1,-1)$ and $(-1,-1,1)$, is therefore not a joint
eigenvalue. Nor can a mixture of joint eigenstates reach it: any state gives
$\ev{\Pi_i}=\sum_\lambda p_\lambda x_i^{(\lambda)}$, with $p_\lambda\geq0$ and $\sum_\lambda p_\lambda=1$,
a convex combination of the allowed vertices, and a vertex of the cube is not a convex combination of
other points of the cube. Hence no state represents $(1,1,1)$. If the solution of a problem with three
variables lies at this vertex, the encoding $x_i=\ev{\Pi_i}$ with the strings $IXX$, $IYY$, $IZZ$ cannot
find it, \textbf{because there is not quantum state that would yield those expectation values over the selected Pauli strings}.



In general, the encoding of the original PCE~\citep{sciorilli_towards_2025}, with the $k$-body strings
$X^{\otimes k}$, $Y^{\otimes k}$ and $Z^{\otimes k}$ on subsets of $k$ qubits, presents both limitations,
since its strings split into families that commute among themselves and strings that anticommute with
them.

These examples show that \textbf{the encoding $\boldsymbol{x_i=\ev{\Pi_i}}$ cannot
represent every point of $\boldsymbol{[-1,1]^m}$, and therefore PCE cannot solve real-variable
optimization problems with it alone}.

\subsection{Full reachability of the solution space by using a scaling factor}
\label{subsec_completeness}

However, from the construction of Sciorilli \emph{et al.}~\citep{sciorilli_towards_2025}
we can guarantee that, with a \namegamma{} $1/m$, that is, encoding each variable as
$\ev{\Pi_i}=x_i/m$, every solution of the hypercube $[-1,1]^m$ can be found. They showed that every bitstring can be encoded with correlators of magnitude $1/m$, and the same
construction extends to real variables, for any choice of strings.

\begin{theorem}[Completeness]
\label{thm_completeness}
Let $\Pi_1,\dots,\Pi_m\in\Pn$ be distinct. For every $\mathbf{x}\in[-1,1]^m$, the operator
\begin{equation}
    \rho_{\mathbf{x}}=\frac{1}{m}\sum_{i=1}^m\frac{\id+x_i\Pi_i}{2^n}
    =\frac{1}{2^n}\Big(\id+\frac1m\sum_{i=1}^m x_i\Pi_i\Big)
    \label{eq_completeness_state}
\end{equation}
is a density matrix with $\tr(\rho_{\mathbf{x}}\Pi_i)=x_i/m$. Hence every $\mathbf{x}\in[-1,1]^m$ is
represented by the expectation values $\ev{\Pi_i}=x_i/m$.
\end{theorem}

\begin{proof}
Each $\rho_i=(\id+x_i\Pi_i)/2^n$ is Hermitian with unit trace, and it is diagonal in the eigenbasis of
$\Pi_i$ with eigenvalues $(1\pm x_i)/2^n$, which are non-negative if and only if $|x_i|\leq1$. The
convex combination $\rho_{\mathbf{x}}$ is therefore a density matrix, and
$\tr(\rho_j\Pi_i)=x_i\delta_{ij}$ gives $\tr(\rho_{\mathbf{x}}\Pi_i)=x_i/m$.
\end{proof}

No condition on the commutation of the strings is needed: being a valid state, $\rho_{\mathbf{x}}$
satisfies every uncertainty relation, including Eq.~\eqref{eq_robertson}, automatically.

\paragraph{The cost of the $1/m$ scaling.}
However, this scaling comes at a price. In the state of Theorem~\ref{thm_completeness} the encoded
expectation values are $\ev{\Pi_i}=x_i/m$, so they shrink towards zero as the number of variables
grows, and the number of shots needed to estimate them with a given precision
diverges. If $\ev{\Pi_i}$ is estimated from $N$ measurement
shots, its standard deviation is
\begin{equation}
    \sigma\big(\ev{\Pi_i}\big)=\frac{\sqrt{1-\ev{\Pi_i}^2}}{\sqrt{N}}=\frac{\sqrt{1-x_i^2/m^2}}{\sqrt{N}} .
    \label{eq_shot_noise}
\end{equation}
The noise does not decrease with $m$, while the signal does. We therefore ask for a relative precision
$\varepsilon$, that is, a standard deviation equal to a fraction $\varepsilon$ of the value to be
measured, $\sigma(\ev{\Pi_i})\leq\varepsilon\,|\ev{\Pi_i}|$ (for instance $\varepsilon=0.01$ for a
precision of $1\%$). The decoded variable $\hat{x}_i=m\,{\ev{\Pi_i}}$ has the same relative
precision, since multiplying by $m$ scales the value and its noise alike. The condition requires
\begin{equation}
    N\geq\frac{1-\ev{\Pi_i}^2}{\varepsilon^2\ev{\Pi_i}^2}=\frac{m^2-x_i^2}{\varepsilon^2x_i^2}
    \;\xrightarrow{\;m\to\infty\;}\;\frac{m^2}{\varepsilon^2x_i^2}
    \label{eq_shots}
\end{equation}
shots. As $m\to\infty$ the expectation values tend to zero and the number of shots diverges as $m^2$.

The factor $1/m$ works for any choice of strings, so it is a lower bound that we want to
improve: the larger the factor, the larger the expectation values and the fewer shots are needed.
\textbf{We look for an encoding that guarantees the whole solution space
$[-1,1]^m$ with a larger factor},
\begin{equation}
    \boxed{\;\ev{\Pi_i}=\gamma_i\,x_i,\qquad x_i\in[-1,1],\qquad \frac1m\leq\gamma_i\leq1\;}
    \label{eq_real_encoding}
\end{equation}
where we call $\gamma_i$ the \textbf{\namegamma{}}. The variables are decoded as
$x_i=\ev{\Pi_i}/\gamma_i$, and the number of shots grows as $1/\gamma_i^2$ instead of $m^2$.

%% file: sections/03b_encoding_factor.tex
\section{\Namegamma{} $\gamma$ that guarantees reachability of the whole solution space}
\label{sec_encoding_factor}

Section~\ref{sec_representability} showed that the encoding $x_i=\ev{\Pi_i}$ cannot represent every
point of $[-1,1]^m$, and that the factor $1/m$ of Theorem~\ref{thm_completeness} always works but at a
shot cost that grows as $m^2$. In this section we establish the conditions that the
\namegamma{} $\gamma$ must satisfy to represent every point and give them a geometric meaning. In Sec.~\ref{sec_compression} we compute the
\namegamma{} for three families of Pauli strings.
\subsection{Necessary conditions for the existence of the \namegamma{} $\gamma$}
\label{subsec_existence}

Every $n$-qubit density matrix admits the generalized Bloch
representation~\citep{kimura_bloch_2003,byrd_positivity_2003}
\begin{equation}
    \rho=\frac{1}{2^n}\Big(\id+\sum_{P\in\Pn}r_P\,P\Big)\equiv\frac{1}{2^n}\left(\id+H\right),
    \label{eq_bloch}
\end{equation}
with $r_P=\ev{P}$, which is Hermitian and has unit trace by construction. The only remaining condition is positivity,
\begin{equation}
    \rho\succeq0\iff H\succeq-\id ,
    \label{eq_positivity}
\end{equation}
that is, the smallest eigenvalue of $H$ must be at least $-1$. 
The spectral-norm condition
$\|H\|_\infty\leq1$ is sufficient, and for a single qubit it is also necessary, since the spectrum of
$H=\mathbf{r}\cdot\boldsymbol{\sigma}$ is $\pm|\mathbf{r}|$ and it reduces to the Bloch ball. For
$n\geq2$, however, the spectrum of a traceless $H$ is not symmetric: the state $\ket{00}\!\bra{00}$ has
$H=ZI+IZ+ZZ$, with eigenvalues $\{3,-1,-1,-1\}$, and every pure state has $\|H\|_\infty=2^n-1$. The
exact condition is therefore Eq.~\eqref{eq_positivity}. Theorem~\ref{thm_completeness} follows from the
sufficient condition, since $\|\frac1m\sum_ix_i\Pi_i\|_\infty\leq\frac1m\sum_i|x_i|\leq1$.

For the encoding~\eqref{eq_real_encoding} the coefficients of the $m$ encoding strings are prescribed,
$r_{\Pi_i}= \langle \Pi_i \rangle = \gamma_ix_i$, while those of the other $4^n-1-m$ strings are free:
\begin{equation}
    H(\mathbf{x},\mathbf{r})=\sum_{i=1}^m\gamma_i x_i\Pi_i+\sum_{P\in\Pn\setminus\Pi}r_PP .
    \label{eq_H_encoding}
\end{equation}

\begin{definition}[Admissible and optimal \namegamma{}s]
\label{def_gamma}
A vector $\boldsymbol{\gamma}\in\mathbb{R}^m_{\geq0}$ is \emph{admissible} for the strings
$\Pi=\{\Pi_1,\dots,\Pi_m\}$ if
\begin{equation}
    \forall\,\mathbf{x}\in[-1,1]^m\ \ \exists\,\mathbf{r}:\quad \id+H(\mathbf{x},\mathbf{r})\succeq0 .
    \label{eq_admissible}
\end{equation}
The \emph{optimal uniform \namegamma{}} is
$\gstar(\Pi)=\max\{\gamma\geq0:\ (\gamma,\dots,\gamma)\ \text{is admissible}\}$.
\end{definition}

The definition has a transparent geometric meaning. Let
\begin{equation}
    \Wset(\Pi)=\left\{\big(\tr(\rho\Pi_1),\dots,\tr(\rho\Pi_m)\big):\ \rho\in\D\right\}
    \label{eq_jnr}
\end{equation}
be the set of jointly attainable expectation values, where $\D$ is the set of $n$-qubit density
matrices, so that $\Wset(\Pi)\subseteq[-1,1]^m$. $\Wset(\Pi)$ is the (convex) joint numerical range of the
strings~\citep{xu_jnr_2024,degois_uncertainty_2023}: it is the linear image of the convex and compact
set $\D$, and it contains the origin (attained by the maximally mixed state). Condition~\eqref{eq_admissible}
is equivalent to
\begin{equation}
\begin{aligned}
    \operatorname{diag}(\boldsymbol{\gamma})\,[-1,1]^m&=[-\gamma_1,\gamma_1]\times\cdots\times[-\gamma_m,\gamma_m]\\
    &\subseteq\Wset(\Pi),
\end{aligned}
    \label{eq_box_in_W}
\end{equation}
since each point $(\gamma_1x_1,\dots,\gamma_mx_m)$ of the box on the left is the vector of expectation
values that encodes one $\mathbf{x}$, and Eq.~\eqref{eq_admissible} asks for a state that attains every
one of them. An admissible $\boldsymbol{\gamma}$ is therefore a centred box (a hyperrectangle of
half-sides $\gamma_i$) that fits inside the set $\Wset(\Pi)$ of attainable expectation values, and the
\namegamma{}s are chosen to make this box as large as possible. For an uniform factor the box is a
hypercube, and $\gstar$ is the half-side of the largest centred hypercube inscribed in $\Wset(\Pi)$.

\subsection{Reduction to the vertices of the hypercube}
\label{subsec_vertices}

Condition~\eqref{eq_admissible} quantifies over a continuum. To see what it asks for, fix a point
$\mathbf{x}$ of the space of solutions and scale it: the largest factor that the strings allow for this
particular point is:
\begin{equation}
    \gmax(\mathbf{x})=\max\{\gamma\geq0:\ \gamma\mathbf{x}\in\Wset(\Pi)\},
    \label{eq_gamma_max_point}
\end{equation}
Since $\Wset(\Pi)$ is not a cube, $\gmax(\mathbf{x})$ differs from one
point to another. For the strings $\{IXX,IYY,IZZ\}$ of Sec.~\ref{subsec_signs}, for instance, the
allowed vertex $(-1,-1,-1)$ has $\gmax=1$, while the forbidden vertex $(1,1,1)$ has only $\gmax=1/3$. The
encoding, however, needs a single factor that works for every $\mathbf{x}$, because the solution of the
problem is not known in advance. A factor $\gamma$ is valid for every point if and only if
$\gamma\leq\gmax(\mathbf{x})$ for all of them, so the largest such factor is the minimum, over all the
points of the space of solutions, of the largest factor of each point,
$\gstar=\min_{\mathbf{x}\in[-1,1]^m}\gmax(\mathbf{x})$. Taking the minimum of these maxima guarantees
that the factor can be used in the whole space. Convexity reduces this minimum over a continuum to a
finite set, the vertices of the hypercube.

\begin{proposition}[Vertex reduction]
\label{prop_vertices}
$\boldsymbol{\gamma}$ is admissible if and only if
$\operatorname{diag}(\boldsymbol{\gamma})\mathbf{v}\in\Wset(\Pi)$ for all
$\mathbf{v}\in\{-1,1\}^m$. Moreover,
\begin{equation}
    \gstar=\min_{\mathbf{x}\in[-1,1]^m}\gmax(\mathbf{x})=\min_{\mathbf{v}\in\{-1,1\}^m}\gmax(\mathbf{v}).
    \label{eq_gamma_star_vertices}
\end{equation}
\end{proposition}

\begin{proof}
The hypercube $[-1,1]^m$ is the convex hull of its vertices, so its image under
$\operatorname{diag}(\boldsymbol{\gamma})$ is contained in the convex set $\Wset(\Pi)$ if and only if the
images of the vertices are. For a fixed vertex, the set $\{\gamma\geq0:\gamma\mathbf{v}\in\Wset\}$ is a
closed interval $[0,\gmax(\mathbf{v})]$ because $\Wset$ is compact, convex and contains the origin, and
$(\gamma,\dots,\gamma)$ is admissible if and only if $\gamma\leq\gmax(\mathbf{v})$ for every vertex.
\end{proof}

The continuous condition over $[-1,1]^m$ thus reduces to the $2^m$ vertices, which are also the hardest
targets for the encoding.

%% file: sections/03c_compression.tex
\section{\Namegamma{} $\gamma$ per family of Pauli strings}
\label{sec_compression}

In this section we compute the \namegamma{} $\gstar$ for three families of Pauli strings,
by solving in closed form the set $\Wset(\Pi)$ of attainable expectation values of each of them.

\begin{figure*}[t]
    \centering
    \includegraphics[width=\textwidth]{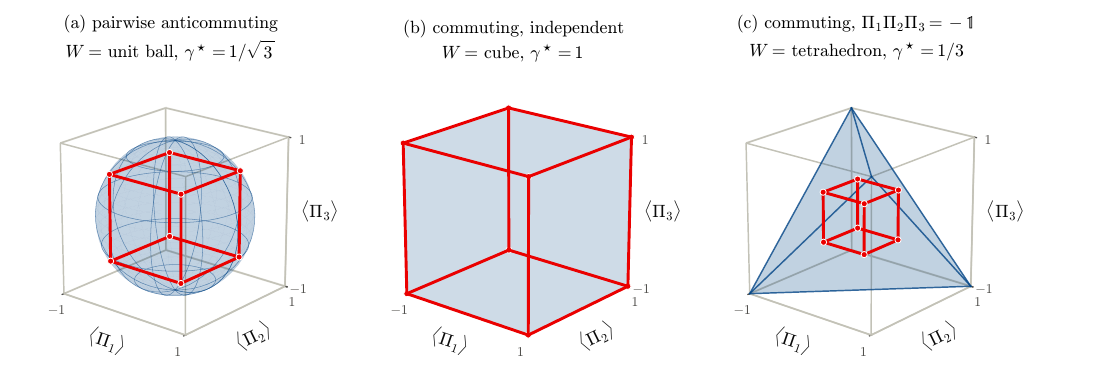}
    \caption{Set $\Wset$ of jointly attainable expectation values (blue) of three Pauli strings, and
    largest centred cube $[-\gstar,\gstar]^3$ inscribed in it (\textcolor{red}{red}), for the three canonical
    structures of Secs.~\ref{subsec_anticommuting}--\ref{subsec_dependent}. (a)~Pairwise anticommuting strings, e.g.\
    $X^{\otimes n},Y^{\otimes n},Z^{\otimes n}$ with odd $n$: $\Wset$ is the unit ball and
    $\gstar=1/\sqrt3$. (b)~Independent commuting strings, e.g.\ $ZZI,IZZ,XXX$: all eight vertices are
    joint eigenvalues, $\Wset=[-1,1]^3$ and $\gstar=1$. (c)~Dependent commuting strings, e.g.\ $XX,YY,ZZ$,
    where the product of two of them gives the third, $XX\cdot YY=-ZZ$: only four vertices of the cube are
    joint eigenvalues, $\Wset$ is the tetrahedron with these four corners and $\gstar=1/3$.}
    \label{fig_jnr}
\end{figure*}

The geometry of $\Wset(\Pi)$ is fixed by the algebra of the strings. Three structures can be solved in
closed form (Fig.~\ref{fig_jnr}), and each one has its own subsection: pairwise anticommuting strings
(Sec.~\ref{subsec_anticommuting}), independent commuting strings (Sec.~\ref{subsec_independent}) and
dependent commuting strings (Sec.~\ref{subsec_dependent}).

\subsection{Anticommuting strings}
\label{subsec_anticommuting}

\begin{proposition}[Anticommuting strings]
\label{prop_anticommuting}
Let $\Pi=\{\Pi_1,\dots,\Pi_m\}\subset\Pn$ be pairwise anticommuting strings. Then $\Wset(\Pi)$ is the
unit Euclidean ball and $\gstar=1/\sqrt{m}$.
\end{proposition}

\begin{proof}
We first compute the square of a linear combination of the strings.
For $\mathbf{c}\in\mathbb{R}^m$, using $\Pi_i^2=\id$ and $\Pi_i\Pi_j=-\Pi_j\Pi_i$ for $i\neq j$,
\begin{equation*}
\begin{aligned}
    \Big(\sum_ic_i\Pi_i\Big)^2&=\sum_ic_i^2\,\Pi_i^2+\sum_{i<j}c_ic_j\,(\Pi_i\Pi_j+\Pi_j\Pi_i)\\
    &=\|\mathbf{c}\|^2\,\id ,
\end{aligned}
\end{equation*}
so every eigenvalue $\lambda$ of $\sum_ic_i\Pi_i$ satisfies $\lambda^2=\|\mathbf{c}\|^2$, that is,
$\lambda=\pm\|\mathbf{c}\|$.

We now compare two subsets of $\mathbb{R}^m$. The first is $\Wset$, the set of vectors
$\mathbf{w}=(\ev{\Pi_1},\dots,\ev{\Pi_m})$ that some state $\rho$ produces. The second is the unit ball
\begin{equation*}
    \mathcal{B}=\{\mathbf{w}\in\mathbb{R}^m:\ \|\mathbf{w}\|\leq1\}.
\end{equation*}
We show $\Wset\subseteq\mathcal{B}$ and $\mathcal{B}\subseteq\Wset$. Since each set contains the other, the
two are equal.

\emph{Proof of $\Wset\subseteq\mathcal{B}$.} Here we must show that every state gives a vector inside the
ball. Let $\rho$ be any state and $\mathbf{w}=(\ev{\Pi_1},\dots,\ev{\Pi_m})$ its vector of expectation
values. If $\mathbf{w}=\mathbf{0}$ there is nothing to prove. Otherwise, taking $\mathbf{c}=\mathbf{w}$,
the operator $\sum_iw_i\Pi_i$ has eigenvalues $\pm\|\mathbf{w}\|$, so its largest eigenvalue is
$\lambda_{\max}=\|\mathbf{w}\|$. Since $w_i=\ev{\Pi_i}$,
\begin{equation*}
\begin{aligned}
    \|\mathbf{w}\|^2&=\sum_iw_i^2=\sum_iw_i\ev{\Pi_i}\\
    &=\Big\langle\sum_iw_i\Pi_i\Big\rangle\leq\lambda_{\max}=\|\mathbf{w}\|,
\end{aligned}
\end{equation*}
because an expectation value never exceeds the largest eigenvalue. Dividing by $\|\mathbf{w}\|$ gives
$\|\mathbf{w}\|\leq1$, that is, $\mathbf{w}\in\mathcal{B}$. Since $\rho$ was arbitrary,
$\Wset\subseteq\mathcal{B}$.

\emph{Proof of $\mathcal{B}\subseteq\Wset$.} Here we must show that every point of the ball is produced by
some state. It is enough to give one such state for each point. Let $\mathbf{w}\in\mathcal{B}$ and take
\begin{equation*}
    \rho=\frac{1}{2^n}\Big(\id+\sum_iw_i\Pi_i\Big).
\end{equation*}
It has unit trace, because the strings are traceless. Its eigenvalues are $(1\pm\|\mathbf{w}\|)/2^n\geq0$,
by the spectrum computed above, so it is positive semidefinite. Since $\tr(\Pi_i\Pi_j)=2^n\delta_{ij}$, it
gives $\tr(\rho\Pi_j)=w_j$. It is therefore a valid state whose vector of expectation values is
$\mathbf{w}$, so $\mathbf{w}\in\Wset$. Since $\mathbf{w}$ was arbitrary, $\mathcal{B}\subseteq\Wset$.


\textbf{Conclusion.} Every state gives a vector in $\mathcal{B}$, and every vector in $\mathcal{B}$ is
given by some state. Therefore $\Wset=\mathcal{B}$: $\Wset$ is the unit ball. Take any vertex
$\mathbf{v}\in\{-1,1\}^m$. Its coordinates satisfy $v_i^2=1$, so the scaled vertex $\gamma\mathbf{v}$ has
norm
\begin{equation*}
    \|\gamma\mathbf{v}\|=\sqrt{\gamma^2v_1^2+\dots+\gamma^2v_m^2}=\sqrt{m\gamma^2}=\gamma\sqrt{m},
\end{equation*}
and it lies in the ball if and only if $\gamma\sqrt{m}\leq1$. The largest $\gamma$ puts the scaled vertex
on the sphere, $1=\gamma\sqrt{m}$, so $\gmax(\mathbf{v})=1/\sqrt{m}$. This is the same for every vertex,
and $\gstar=1/\sqrt{m}$: the largest centred cube inside the ball has all its $2^m$ corners on the sphere,
as Fig.~\ref{fig_jnr}(a) shows for $m=3$.
\begin{equation*}
    \boxed{\Wset=\mathcal{B},\qquad\gstar=\frac{1}{\sqrt{m}}}\qedhere
\end{equation*}
\end{proof}

\subsection{Independent commuting strings}
\label{subsec_independent}

Commutation alone does not fix $\Wset$, because commuting strings can still depend on each other:
multiplying some of them can give another one. In $\{IXX,IYY,IZZ\}$ the product of the first two is the
third, $IXX\cdot IYY=-IZZ$, which is Eq.~\eqref{eq_product_relation}. In $\{ZI,IZ,ZZ\}$, likewise,
$ZI\cdot IZ=ZZ$. We write such a dependence as a \emph{product relation}. Numbering the strings
$1,\dots,m$, a product relation is a non-empty subset $A\subseteq\{1,\dots,m\}$ of the strings whose
product is the identity up to a sign,
\begin{equation}
    \prod_{i\in A}\Pi_i=s_A\,\id,\qquad s_A=\pm1 .
    \label{eq_product_relation_general}
\end{equation}
The sign $s_A$ can only be $\pm1$, because the product of commuting Pauli strings is Hermitian and squares
to the identity, $\big(\prod_{i\in A}\Pi_i\big)^2=\prod_{i\in A}\Pi_i^2=\id$. It is not a free choice: the
product of the strings in $A$ is a definite operator, so $s_A$ is either $+1$ or $-1$, fixed by the
strings themselves. Both examples above have
$A=\{1,2,3\}$, with $s_A=-1$ for $\{IXX,IYY,IZZ\}$ and $s_A=+1$ for $\{ZI,IZ,ZZ\}$. Since $\Pi_i^2=\id$, a
relation states that any string of $A$ is, up to the sign $s_A$, the product of the other strings of $A$.
We distinguish two kinds of commuting strings:
\begin{itemize}
    \item \emph{Independent} strings have no product relation: none of them can be obtained by
    multiplying the others. An example is $\{ZZI,IZZ,XXX\}$, whose products $ZIZ$, $-YYX$, $-XYY$ and
    $-YXY$ are never proportional to the identity.
    \item \emph{Dependent} strings have at least one product relation: some string is, up to a sign,
    the product of others, as in the two examples above.
\end{itemize}
The two kinds give different sets $\Wset$. Independent strings are treated in this subsection, and
dependent strings in Sec.~\ref{subsec_dependent}.

\begin{proposition}[Independent commuting strings]
\label{prop_independent}
Let $\Pi=\{\Pi_1,\dots,\Pi_m\}\subset\Pn$ be pairwise commuting and independent strings. Then
$\Wset(\Pi)=[-1,1]^m$ and $\gstar=1$. In particular, every vertex of the cube is a joint eigenvalue of the
strings.
\end{proposition}

\begin{proof}
We must show that, given any $\mathbf{x}\in[-1,1]^m$, there always exists a state $\rho$ whose expectation values of the strings are $\mathbf{x}$,
\begin{equation*}
    \tr(\rho\Pi_i)=x_i,\qquad i=1,\dots,m .
\end{equation*}
It is enough to give one such state for each $\mathbf{x}$. We build it in three steps: a Clifford
unitary transforms the strings into single-qubit $Z$ operators, in that basis we build a valid state
with the required expectation values, and we transform this state back to the original basis.

\emph{Step 1: the strings become single-qubit $Z$ operators.} A Clifford unitary $U$ is a circuit of
Hadamard, phase and CNOT gates, and it maps every Pauli string to another Pauli string,
$\Pi\mapsto U\Pi U^\dagger$, up to a sign. By the stabilizer
formalism~\citep{gottesman_stabilizer_1997,nielsen_quantum_2010}, for independent commuting strings
there is a Clifford unitary that transforms each of them into a single-qubit $Z$, each one on a
different qubit,
\begin{equation}
    U\Pi_iU^\dagger=s_iZ_i,\qquad s_i=\pm1,\quad i=1,\dots,m .
    \label{eq_clifford_diagonalization}
\end{equation}
For instance, $XX$ and $ZZ$ commute and are independent. A CNOT from qubit 1 to qubit 2 maps
$ZZ\mapsto IZ$ and $XX\mapsto XI$, and a Hadamard on qubit 1 then maps $XI\mapsto ZI$: measuring $XX$
and $ZZ$ is measuring $Z$ on two separate qubits after this circuit, which is the usual Bell
measurement. Since every string becomes the $Z$ of its own qubit, and no two strings can share the same
qubit, there must be at least one qubit per string, $m\leq n$.

\emph{Step 2: a valid state in the new basis.} In the new basis each $Z_i$ acts on its own qubit, so
its expectation value can be chosen independently of the others. We need qubit $i$ to have
$\ev{Z_i}=s_ix_i$, with the sign $s_i$ of Eq.~\eqref{eq_clifford_diagonalization}, which cancels in
Step 3. The single-qubit state $(\id+aZ)/2$ sits on the $z$ axis of the Bloch ball and has
$\ev{Z}=a$. It is a valid state whenever $|a|\leq1$, because its eigenvalues $(1\pm a)/2$ are
non-negative. We take $a=s_ix_i$ on each qubit $i\leq m$, which is allowed because
$|s_ix_i|=|x_i|\leq1$, and leave the remaining $n-m$ qubits maximally mixed, since they play no role:
\begin{equation*}
    \sigma=\bigotimes_{i=1}^m\frac{\id+s_ix_iZ}{2}\ \otimes\ \Big(\frac{\id}{2}\Big)^{\otimes(n-m)}.
\end{equation*}
This is a valid state with $\ev{Z_i}=s_ix_i$ for $i=1,\dots,m$.

\emph{Step 3: back to the original basis.} We define $\rho=U^\dagger\sigma U$. It is a valid state,
because conjugation by a unitary preserves the trace and the eigenvalues, and $\sigma=U\rho U^\dagger$
is this same state seen in the new basis. Its expectation values of the strings are
\begin{equation*}
\begin{aligned}
    \tr(\rho\Pi_i)&=\tr(U^\dagger\sigma U\Pi_i)=\tr(\sigma\,U\Pi_iU^\dagger)\\
    &=s_i\tr(\sigma Z_i)=s_i^2x_i=x_i .
\end{aligned}
\end{equation*}
The first equality substitutes $\rho$. The second uses that the trace is cyclic, $\tr(AB)=\tr(BA)$,
with $A=U^\dagger$ and $B=\sigma U\Pi_i$, so $U^\dagger$ moves from the front to the back: measuring
$\Pi_i$ on the rotated state $\rho$ is the same as measuring the rotated string $U\Pi_iU^\dagger$ on
$\sigma$. The third is Eq.~\eqref{eq_clifford_diagonalization}, the fourth is $\ev{Z_i}=s_ix_i$ in
$\sigma$, and the last uses $s_i^2=1$. The state $\rho$ is not unique: any state whose qubit $i$ has
$\ev{Z_i}=s_ix_i$ in the new basis would do, and the product state $\sigma$ is simply the easiest one to
write down.

\textbf{Conclusion.} For every $\mathbf{x}\in[-1,1]^m$ we have found a state $\rho$ whose expectation
values of the strings are $\mathbf{x}$, so $\Wset=[-1,1]^m$. In particular every vertex $\mathbf{v}$ is a
joint eigenvalue: if $\ket{z}$ is the computational basis state with $Z_i\ket{z}=s_iv_i\ket{z}$ for
$i\leq m$, the state $\ket{\psi}=U^\dagger\ket{z}$ satisfies
$\Pi_i\ket{\psi}=U^\dagger(s_iZ_i)\ket{z}=v_i\ket{\psi}$ for every $i$. Since $\Wset$ is the whole cube,
the largest centred cube inscribed in it is the cube itself, and $\gstar=1$.
\begin{equation*}
    \boxed{\Wset=[-1,1]^m,\qquad\gstar=1}\qedhere
\end{equation*}
\end{proof}

\subsection{Dependent commuting strings}
\label{subsec_dependent}

Dependent strings, defined in Sec.~\ref{subsec_independent}, have at least one product
relation~\eqref{eq_product_relation_general}, and each relation restricts the vertices of the cube that
the strings can reach. We say that a vertex $\mathbf{v}\in\{-1,1\}^m$ \emph{satisfies} the relation $A$
if its coordinates multiply like the strings do, $\prod_{i\in A}v_i=s_A$.

\begin{proposition}[Dependent commuting strings]
\label{prop_dependent}
Let $\Pi=\{\Pi_1,\dots,\Pi_m\}\subset\Pn$ be pairwise commuting and dependent strings. A vertex
$\mathbf{v}\in\{-1,1\}^m$ of the cube is a joint eigenvalue of the strings if and only if it satisfies
every product relation~\eqref{eq_product_relation_general}, and each relation forbids half of the
vertices. $\Wset(\Pi)$ is the polytope whose corners are these vertices, and $\gstar<1$. More precisely,
$1/m\leq\gstar\leq1-2/m$.
\end{proposition}

\begin{proof}
The proof generalizes the example $\{IXX,IYY,IZZ\}$ of Sec.~\ref{subsec_signs} and goes in four steps
and a conclusion. The joint eigenstates sit on vertices of the cube (Step 1), so $\Wset$ is the polytope
of the allowed vertices (Step 2). Each product relation forbids half of the vertices (Step 3), and the
vertices that satisfy all the relations are exactly the allowed ones (Step 4). In the conclusion, the
forbidden vertices give the bounds on $\gstar$.

\emph{Step 1: the joint eigenstates sit on vertices of the cube.} Commuting strings have a joint
eigenbasis $\{\ket{\lambda}\}$, as in Eq.~\eqref{eq_joint_eigenbasis}:
\begin{equation*}
    \Pi_i\ket{\lambda}=v_i^{(\lambda)}\ket{\lambda},\qquad v_i^{(\lambda)}\in\{-1,1\},
\end{equation*}
where the eigenvalues are $\pm1$ because $\Pi_i^2=\id$. A joint eigenstate $\ket{\lambda}$ therefore gives
$\ev{\Pi_i}=v_i^{(\lambda)}$ for every $i$: its vector of expectation values is the vertex
$\mathbf{v}^{(\lambda)}$ of the cube $[-1,1]^m$. We call a vertex \emph{allowed} if it is the joint
eigenvalue of some joint eigenstate, and \emph{forbidden} otherwise.

\emph{Step 2: every state is a mixture of allowed vertices.} Any state $\rho$ has populations
$p_\lambda=\bra{\lambda}\rho\ket{\lambda}$ in the joint eigenbasis, with $p_\lambda\geq0$ and
$\sum_\lambda p_\lambda=1$, and
\begin{equation*}
    \ev{\Pi_i}=\sum_\lambda p_\lambda\,v_i^{(\lambda)} .
\end{equation*}
The vector of expectation values of $\rho$ is thus a weighted average of allowed vertices, with the
populations as weights. Conversely, every weighted average of allowed vertices is attained by the
mixture $\rho=\sum_\lambda p_\lambda\ket{\lambda}\!\bra{\lambda}$. Hence $\Wset$ is the set of weighted
averages of the allowed vertices, that is, the polytope whose corners are the allowed vertices.

\emph{Step 3: each product relation forbids half of the vertices.} This is the argument of
Sec.~\ref{subsec_signs}. Let $A$ be a product relation and $\ket{\lambda}$ a joint eigenstate with
eigenvalue $\mathbf{v}$. Applying the product of the strings of $A$ to it,
\begin{equation*}
    s_A\ket{\lambda}=\Big(\prod_{i\in A}\Pi_i\Big)\ket{\lambda}=\Big(\prod_{i\in A}v_i\Big)\ket{\lambda},
\end{equation*}
so every allowed vertex satisfies the relation, $\prod_{i\in A}v_i=s_A$. The product
$\prod_{i\in A}v_i$ only records whether the number of coordinates $v_i$, $i\in A$, equal to $-1$ is even
($+1$) or odd ($-1$). If all coordinates but one, $v_j$ with $j\in A$, are fixed, the two values of $v_j$
give one even and one odd count. Hence half of the $2^m$ vertices have product $+1$ and half have $-1$,
and the half with product $-s_A$ is forbidden. For $\{ZI,IZ,ZZ\}$ the
relation reads $v_1v_2v_3=+1$, that is, $v_3=v_1v_2$: the correlation of the two spins is fixed by their
individual values. Of the eight vertices, the four with $v_1v_2v_3=-1$ are forbidden, for instance
$(1,1,-1)$, both spins up ($\ev{ZI}=\ev{IZ}=1$) and yet anticorrelated ($\ev{ZZ}=-1$).

A forbidden vertex $\mathbf{v}$ is not in $\Wset$, because by Step 2 it would have to be a weighted
average of allowed vertices, and a vertex of the cube is not a weighted average of other points of the
cube. Since $\Wset$ is closed, $\gamma\mathbf{v}\in\Wset$ only for $\gamma<1$, so $\gmax(\mathbf{v})<1$
and $\gstar<1$.

\emph{Step 4: which vertices are allowed.} Step 3 shows that every allowed vertex satisfies every
product relation. We now show the converse: every vertex that satisfies all the relations is allowed.
The idea is to split the strings into independent ones, whose signs are free, and dependent ones, whose
signs are fixed by the others.

\emph{(i) Select the independent strings.} We go through the strings in order, $\Pi_1,\Pi_2,\dots$, and
ask for each one whether it is, up to a sign, a product of the strings kept so far. If it is not, we keep
it; if it is, we discard it. For $\{IXX,IYY,IZZ\}$, $IXX$ is kept, because nothing has been kept yet;
$IYY$ is kept, because it is not $\pm IXX$; and $IZZ$ is discarded, because $IZZ=-IXX\cdot IYY$. By
construction, no kept string is a product of the others, so the kept strings are independent, and every
discarded string is, up to a sign, a product of kept ones,
\begin{equation*}
    \Pi_j=s_{A_j}\prod_{i\in A_j,\ i\neq j}\Pi_i ,
\end{equation*}
where $A_j$ contains $j$ and the kept strings of this product, and $s_{A_j}=\pm1$. Multiplying both sides
by $s_{A_j}\Pi_j$ and using $s_{A_j}^2=1$ and $\Pi_j^2=\id$ gives
\begin{equation}
    \prod_{i\in A_j}\Pi_i=s_{A_j}\id ,
    \label{eq_relation_Aj}
\end{equation}
so the set $A_j$ is a product relation~\eqref{eq_product_relation_general}, and $s_{A_j}$ is its sign. In
the example, $A_3=\{1,2,3\}$ and $s_{A_3}=-1$: $IXX\cdot IYY\cdot IZZ=-\id$.

\emph{(ii) The kept strings take any combination of signs.} Let $k$ be the number of kept strings, so
that of the $m$ strings, $k$ are kept and $m-k$ are discarded. The $k$ kept strings commute and are
independent (they commute by the hypothesis of this case, and they are independent by the way they
were selected in the previous step), so by Proposition~\ref{prop_independent} every combination of their signs is a joint
eigenvalue: for any choice $v_i=\pm1$ on the kept strings, $2^k$ choices in all, there is a state
$\ket{\psi}$ with $\Pi_i\ket{\psi}=v_i\ket{\psi}$ for every kept $i$. This fixes $k$ of the $m$
coordinates of a vertex of $[-1,1]^m$. The other $m-k$ coordinates, those of the discarded strings,
remain to be determined.

\emph{(iii) The discarded strings follow.} The $m-k$ coordinates of the discarded strings are not free:
the same state $\ket{\psi}$ is also an eigenstate of every discarded string, because a discarded string
is a product of kept ones:
\begin{equation*}
\begin{aligned}
    \Pi_j\ket{\psi}&=s_{A_j}\prod_{i\in A_j,\ i\neq j}\Pi_i\ket{\psi}\\
    &=\Big(s_{A_j}\prod_{i\in A_j,\ i\neq j}v_i\Big)\ket{\psi}=v_j\ket{\psi},
\end{aligned}
\end{equation*}
with $v_j=s_{A_j}\prod_{i\in A_j,\ i\neq j}v_i$. Hence $\ket{\psi}$ is a joint eigenstate of all the $m$
strings, and its vertex in $[-1,1]^m$ has the $k$ chosen signs on the kept strings and the $m-k$ signs
$v_j$ on the discarded ones.

\emph{(iv) The allowed vertices.} For each of the $2^k$ combinations of signs on the kept strings, (ii) and (iii)
give an allowed vertex. Its other $m-k$ coordinates are fixed by the product
relations~\eqref{eq_relation_Aj}: each $v_j$ is the product of the signs of the kept strings in $A_j$,
times $s_{A_j}$. Conversely, a vertex that satisfies every product relation satisfies in
particular~\eqref{eq_relation_Aj}, so its discarded coordinates are fixed by its kept ones in the same
way, and it is one of these $2^k$ vertices. Together with Step 3, the allowed vertices are exactly these
$2^k$ of the $2^m$ vertices of the cube.

In the example, $k=2$: $v_1$ and $v_2$ are free and $v_3=-v_1v_2$, so the $2^2=4$ allowed vertices are
$(1,1,-1)$, $(1,-1,1)$, $(-1,1,1)$ and $(-1,-1,-1)$, the four corners of the tetrahedron of
Fig.~\ref{fig_jnr}(c).

\textbf{Conclusion.} By Steps 2 and 4, $\Wset$ is the polytope whose corners are the vertices that
satisfy every product relation, that is, the convex hull ($\operatorname{conv}$) of these vertices. We
now bound $\gstar$
from above. Let $A$ be a product relation,
$a=|A|$ the number of its strings, and $\mathbf{v}^*$ a vertex that violates it, $\prod_{i\in A}v^*_i=-s_A$. We
use the linear function
\begin{equation*}
    f(\mathbf{y})=\sum_{i\in A}v^*_iy_i .
\end{equation*}
Let $\mathbf{v}$ be an allowed vertex. By Step 3 it satisfies the relation, $\prod_{i\in A}v_i=s_A$, so it
differs from $\mathbf{v}^*$ in an odd number $d\geq1$ of the coordinates of $A$. Substituting
$\mathbf{v}$ in $f$,
\begin{equation*}
    f(\mathbf{v})=\sum_{i\in A}v^*_iv_i=(a-d)-d=a-2d\leq a-2 .
\end{equation*}
By Step 2 every point $\mathbf{y}\in\Wset$ is a weighted average of allowed vertices, and $f$ is linear,
so $f(\mathbf{y})\leq a-2$ as well. For the scaled vertex,
$f(\gamma\mathbf{v}^*)=\gamma\sum_{i\in A}(v^*_i)^2=\gamma a$. Hence $\gamma\mathbf{v}^*\in\Wset$ requires
$\gamma a\leq a-2$, that is,
\begin{equation*}
    \gmax(\mathbf{v}^*)\leq1-\frac{2}{a} .
\end{equation*}
This holds for every relation $A$, so $\gstar\leq\min_A(1-2/|A|)$. A relation contains at most the $m$
strings, $|A|\leq m$, which gives $\gstar\leq1-2/m$. It also contains at least three: $|A|=1$ would make
a string equal to $\pm\id$, and $|A|=2$ would make two strings equal up to a sign, while the strings are
distinct elements of $\Pn$.

For the lower bound, Theorem~\ref{thm_completeness} gives, for every $\mathbf{x}\in[-1,1]^m$, a state
with $\ev{\Pi_i}=x_i/m$, so $\gstar\geq1/m$ for any strings. Together with the upper bound, the \namegamma{} of
dependent commuting strings is bounded on both sides, with the minimum running over the product
relations $A$:
\begin{equation*}
    \boxed{\begin{aligned}
        &\Wset=\operatorname{conv}\Big\{\mathbf{v}\in\{-1,1\}^m:\ \textstyle\prod_{i\in A}v_i=s_A\ \forall A\Big\},\\
        &\frac1m\leq\gstar\leq\min_A\Big(1-\frac{2}{|A|}\Big)\leq1-\frac2m
    \end{aligned}}\qedhere
\end{equation*}
\end{proof}



%% file: sections/03d_qubit_compression.tex
\section{Qubit compression requires rescaling the variables}
\label{sec_qubit_compression}

PCE saves qubits by encoding more variables $m$ than qubits $n$, i.e.\ $m>n$. In this section we show
that, to keep the sublinear scaling of the number of qubits with the number of variables in
real-variable PCE, a \namegamma{} strictly smaller than one, $\gstar<1$, is needed: the case
$\gstar=1$ is only possible with $m\leq n$, that is, at least one qubit per variable. We first count how many
strings each of the three families of Sec.~\ref{sec_compression} admits on $n$ qubits, and then show that
only one of them keeps the whole hypercube.

\subsection{How many variables fit in $n$ qubits}
\label{subsec_string_count}

\begin{table*}[t]
\centering
\small
\setlength{\tabcolsep}{4pt}
\renewcommand{\arraystretch}{1.25}
\begin{tabular}{@{}>{\raggedright\arraybackslash}p{2.6cm}>{\raggedright\arraybackslash}p{3.4cm}%
>{\raggedright\arraybackslash}p{3.8cm}>{\raggedright\arraybackslash}p{2.4cm}%
>{\raggedright\arraybackslash}p{3.2cm}@{}}
\toprule
Strings & Attainable set $\Wset$ & $\gstar$ & Largest $m$ variables on $n$ qubits & Result \\
\midrule
Pairwise anticommuting & unit ball & $1/\sqrt m$ & $2n+1$
    & Proposition~\ref{prop_anticommuting}, Ref.~\citep{sarkar_commuting_2019} \\
Commuting, independent & cube $[-1,1]^m$ & $1$ & $n$
    & Proposition~\ref{prop_independent}, Corollary~\ref{cor_compression} \\
Commuting, dependent & polytope whose corners are the $2^k$ allowed vertices
    & $1/m\leq\gstar\leq\min_A(1-2/|A|)\leq1-2/m$ & $2^n-1$
    & Proposition~\ref{prop_dependent}, Eq.~\eqref{eq_commuting_count} \\
\midrule
Any & -- & $1/m\leq\gstar\leq1$, with $\gstar=1$ only for commuting independent strings
    & $4^n-1$\newline
    $3\binom{n}{k}$ ($k$-body)\newline
    $n$ ($\gstar=1$) & Theorem~\ref{thm_completeness}, Corollary~\ref{cor_compression} \\
\bottomrule
\end{tabular}
\caption{Attainable set $\Wset$ and largest \namegamma{} $\gstar$ of $m$ Pauli strings
$\Pi_1,\dots,\Pi_m$ on $n$ qubits. $\Wset$ is the set of vectors of expectation values
$(\ev{\Pi_1},\dots,\ev{\Pi_m})$ that some quantum state produces, and $\gstar$ is the half-side of the
largest centred cube $[-\gstar,\gstar]^m$ inside $\Wset$: every $\mathbf{x}\in[-1,1]^m$ can then be encoded
as $\ev{\Pi_i}=\gstar x_i$. A \emph{product relation} is a subset $A$ of the strings whose product is the
identity up to a sign, $\prod_{i\in A}\Pi_i=s_A\id$ with $s_A=\pm1$, and $|A|$ is the number of strings in
it. Commuting strings are \emph{independent} if they have no product relation and \emph{dependent}
otherwise. Dependent strings contain $k$ independent strings, and the others are products of these; the
$2^k$ \emph{allowed vertices} are the vertices $\mathbf{v}\in\{-1,1\}^m$ that satisfy every relation,
$\prod_{i\in A}v_i=s_A$. The column ``Largest $m$ on $n$ qubits'' gives the largest number of strings, that
is, of variables, that each family admits on $n$ qubits. In the last row, $4^n-1$ is the
number of non-trivial Pauli strings; $3\binom{n}{k}$ is the number of $k$-body strings of the PCE
in~\citep{sciorilli_towards_2025}, the permutations of $X^{\otimes k}$, $Y^{\otimes k}$ and
$Z^{\otimes k}$ on $k$ of the $n$ qubits, each made of a single Pauli matrix; and $n$ is the largest
number of strings that keeps the whole cube, $\gstar=1$.}
\label{tab_summary_compression}
\end{table*}

The three canonical families also differ in how many strings they admit on $n$
qubits, that is, in how many variables they can encode.
\begin{itemize}
    \item \emph{Independent commuting strings}: at most $n$. As shown in the proof of
    Proposition~\ref{prop_independent}, each string becomes, after a change of basis, the $Z$ of its own
    qubit.
    \item \emph{Anticommuting strings}: at most $2n+1$. Sarkar and van den
    Berg~\citep{sarkar_commuting_2019} showed that a set of pairwise anticommuting Pauli strings on $n$
    qubits has at most $2n+1$ elements, and that this size is attained. An example is the Jordan--Wigner
    set $X_1$, $Y_1$, $Z_1X_2$, $Z_1Y_2$, \dots, $Z_1\cdots Z_{n-1}X_n$, $Z_1\cdots Z_{n-1}Y_n$, together
    with $Z_1\cdots Z_n$. Anticommuting strings therefore save at most about a factor of two in qubits,
    $n\geq(m-1)/2$, and their \namegamma{} is $\gstar=1/\sqrt{m}\geq1/\sqrt{2n+1}$.
    \item \emph{Dependent commuting strings}: at most $2^n-1$. By Step 4(i) of the proof of
    Proposition~\ref{prop_dependent}, the $m$ strings split into $k$ independent strings and $m-k$
    strings that are, up to a sign, products of them, and $k\leq n$ by
    Proposition~\ref{prop_independent}. Every string is thus, up to a sign, the product of a non-empty
    subset of the $k$ independent strings, and two different strings need two different subsets. There
    are $\binom{k}{i}$ subsets of $i$ independent strings, so
    \begin{equation}
        m\leq\sum_{i=1}^{k}\binom{k}{i}=2^k-1\leq2^n-1 .
        \label{eq_commuting_count}
    \end{equation}
    The bound is attained by the $2^n-1$ strings made only of $Z$ and $\id$, which are all the products
    of $Z_1,\dots,Z_n$. Dependent commuting strings can therefore encode exponentially many variables,
    with the \namegamma{} bounded as in Proposition~\ref{prop_dependent}.
\end{itemize}

\subsection{No compression without rescaling}
\label{subsec_no_compression}

The three canonical families only cover families of a single kind, in which all pairs anticommute
or all pairs commute. Real encodings, such as the $k$-body strings of the original
PCE~\citep{sciorilli_towards_2025}, mix both kinds. The next result applies to any family: whatever
its structure, the whole cube is reached only by independent commuting strings, and such
a family has at most one string per qubit.

\begin{corollary}[No compression without rescaling]
\label{cor_compression}
Let $\Pi=\{\Pi_1,\dots,\Pi_m\}$ be Pauli strings on $n$ qubits. The following are equivalent:
\begin{enumerate}
    \item[(i)] $\gstar(\Pi)=1$, that is, every point of the cube $[-1,1]^m$ is a vector of expectation
    values $(\ev{\Pi_1},\dots,\ev{\Pi_m})$ of some state;
    \item[(ii)] the strings commute pairwise and are independent.
\end{enumerate}
A family satisfying (ii) has at most $n$ strings. Therefore the whole cube requires $n\geq m$, at least
one qubit per variable, and every compressed encoding, $m>n$, has $\gstar<1$.
\end{corollary}

\begin{proof}
We prove (i)$\Rightarrow$(ii), then (ii)$\Rightarrow$(i), and finally the bound $m\leq n$.

\emph{(i)$\Rightarrow$(ii).} If $\gstar=1$, every vertex $\mathbf{v}\in\{-1,1\}^m$ belongs to $\Wset$: for
each $\mathbf{v}$ there is a state $\rho$ with $\ev{\Pi_i}=v_i$ for all $i$. Since $\Pi_i$ has
eigenvalues $\pm1$, $\ev{\Pi_i}=v_i$ is only possible if $\rho$ lies entirely in the eigenspace of $\Pi_i$
with eigenvalue $v_i$, that is, $\Pi_i\rho=v_i\rho$. This holds for all $i$ at once, so
\begin{equation*}
    \Big(\prod_{i\in A}\Pi_i\Big)\rho=\Big(\prod_{i\in A}v_i\Big)\rho
    \quad\text{for every subset } A .
\end{equation*}
Two consequences follow.
\begin{itemize}
    \item \emph{The strings commute.} Commutation is a property of pairs, so we take any two strings
    $\Pi_i$ and $\Pi_j$, that is, the subset $A=\{i,j\}$. Applying them one after the other,
    $\Pi_i\Pi_j\rho=v_j\Pi_i\rho=v_iv_j\rho$, and in the other order $\Pi_j\Pi_i\rho=v_iv_j\rho$ too. If
    the two strings anticommuted, $\Pi_i\Pi_j=-\Pi_j\Pi_i$, we would get $v_iv_j\rho=-v_iv_j\rho$, so
    $\rho=0$, which is not a state. Hence every pair commutes.
    \item \emph{The strings are independent.} Given a subset $A$ of any size, if there were a relation
    $\prod_{i\in A}\Pi_i=s_A\id$, every vertex would have to satisfy $\prod_{i\in A}v_i=s_A$. The vertex
    obtained by flipping one sign inside $A$ violates it, so it is not in $\Wset$.
\end{itemize}

\emph{(ii)$\Rightarrow$(i).} If the strings commute and are independent, Proposition~\ref{prop_independent}
gives $\Wset=[-1,1]^m$, so $\gstar=1$.

\emph{At most $n$ strings.} As shown in the proof of Proposition~\ref{prop_independent}, independent
commuting strings become, after a change of basis, single $Z$ operators on different qubits. Each string
needs its own qubit, so $m\leq n$. The bound is attained, for instance, by $Z_1,\dots,Z_n$.
\end{proof}
\noindent\fbox{\parbox{\dimexpr\columnwidth-2\fboxsep-2\fboxrule\relax}{%
\textbf{Consequence: compression requires rescaling.}
In real-variable PCE on $[-1,1]^m$, an encoding has only one of two properties:
\begin{itemize}
    \item \emph{Full reachability.} The whole cube $[-1,1]^m$ is attainable, $\gstar=1$. This needs $m\leq n$
    commuting independent strings, so there is no compression.
    \item \emph{Compression.} $m>n$ variables on $n$ qubits. Then $\gstar<1$: only the shrunken cube
    $[-\gstar,\gstar]^m$ is guaranteed, and the variables must be encoded as $\ev{\Pi_i}=\gstar x_i$.
\end{itemize}
}}

\medskip
The rescaling is paid in measurements. Replacing $\ev{\Pi_i}=\gstar x_i$ in Eq.~\eqref{eq_shots}, the
number of shots for a relative precision $\varepsilon$ grows as $1/(\varepsilon\gstar x_i)^2$. For
instance, $m$ anticommuting strings give $\gstar=1/\sqrt{m}$, and the shots grow linearly with $m$.
\medskip
No choice of strings or circuit avoids this trade-off: it follows from the algebra of Pauli strings
alone. The result concerns encodings in which each variable is the expectation value of one Pauli
string; other observables or non-linear decodings of the measurements fall outside it. It is the
real-variable counterpart of the universal margin analyzed for binary relaxations in
Ref.~\citep{hadfield_nofree_2026}.

Table~\ref{tab_summary_compression} collects the results of this section.

%% file: sections/07_acknowledgments.tex
\section*{Acknowledgments}
This work was carried out within the framework of Quantum4Health, an initiative of QuantumES, a public programme funded by Red.es and promoted by DigitalES to foster quantum technology development and adoption in Spain, and of the project Q-STARS, Soluciones y Tecnologías Cuánticas para Sectores Avanzados y Resilientes (ITC-20251224). Q-STARS has received funding from CDTI with ERDF (FEDER) funds 2021–2027 through the Consorcios Regionales INNTERCONECTA-STEP programme, with the support of the Ministerio de Ciencia, Innovación y Universidades, and is co-funded by the European Union. The views expressed are solely those of the authors; neither CDTI nor the European Commission is responsible for any use that may be made of the information contained herein.

%% file: sections/A_pauli_algebra.tex
\section{Commutation of Pauli strings}
\label{app_pauli_commutation}

In this appendix we derive when two Pauli strings commute or anticommute, and the form of
their product used in Sec.~\ref{subsec_uncertainty}.
A Pauli string is a tensor product of single-qubit Pauli matrices,
\begin{equation}
    P=\sigma_{p_1}\otimes\sigma_{p_2}\otimes\cdots\otimes\sigma_{p_n},\qquad p_k\in\{0,x,y,z\},
    \label{eq_pauli_string}
\end{equation}
with $\sigma_0=\id$ and $\sigma_x=X$, $\sigma_y=Y$, $\sigma_z=Z$. The product of two strings $P$ and $Q$
acts qubit by qubit,
\begin{equation}
    PQ=(\sigma_{p_1}\sigma_{q_1})\otimes(\sigma_{p_2}\sigma_{q_2})\otimes\cdots\otimes(\sigma_{p_n}\sigma_{q_n}),
    \label{eq_pauli_product}
\end{equation}
so it is fixed by the single-qubit products. For $a,b\in\{x,y,z\}$ these are
\begin{equation}
    \sigma_0\sigma_a=\sigma_a\sigma_0=\sigma_a,\qquad
    \sigma_a\sigma_b=\delta_{ab}\,\id+i\epsilon_{abc}\,\sigma_c ,
    \label{eq_pauli_algebra}
\end{equation}
with $\epsilon_{abc}$ the Levi-Civita symbol and a sum over $c$. On each qubit $k$ there are therefore
two cases:
\begin{itemize}
    \item One of the two factors is the identity, or both are the same Pauli matrix
    ($\sigma_a\sigma_a=\id$). Then $\sigma_{p_k}\sigma_{q_k}$ is a single Pauli matrix (or $\id$), and
    the two factors commute, $\sigma_{p_k}\sigma_{q_k}=\sigma_{q_k}\sigma_{p_k}$.
    \item The two factors are different Pauli matrices, $p_k=a\neq q_k=b$. Then
    $\sigma_a\sigma_b=i\epsilon_{abc}\sigma_c$ with $c$ the third index, and since
    $\epsilon_{bac}=-\epsilon_{abc}$, $\sigma_b\sigma_a=-i\epsilon_{abc}\sigma_c$: the two factors
    anticommute, $\sigma_{p_k}\sigma_{q_k}=-\sigma_{q_k}\sigma_{p_k}$, and their product carries a phase
    $\pm i$.
\end{itemize}
We denote the set of positions of the second kind by $K_{PQ}$, and their number by $s(P,Q)=|K_{PQ}|$.
Collecting the phases in Eq.~\eqref{eq_pauli_product},
\begin{equation}
    PQ=\Big(\prod_{k\in K_{PQ}}i\,\epsilon_{p_kq_kc_k}\Big)\,R=\pm\,i^{\,s(P,Q)}\,R,
    \label{eq_pauli_product_phase}
\end{equation}
where $R$ is again a Pauli string: $\sigma_{c_k}$ on the positions $k\in K_{PQ}$ and the single Pauli
matrix $\sigma_{p_k}\sigma_{q_k}$ (or $\id$) on the others. Exchanging the order of the factors flips the
sign of every position in $K_{PQ}$ and leaves the others unchanged, so
\begin{equation}
    QP=\Big(\prod_{k\in K_{PQ}}-i\,\epsilon_{p_kq_kc_k}\Big)\,R=(-1)^{s(P,Q)}\,PQ ,
    \label{eq_pauli_product_phase_2}
\end{equation}

Therefore,
\begin{equation}
\begin{aligned}
    PQ&=(-1)^{s(P,Q)}\,QP,\\
    [P,Q]&=\left[1-(-1)^{s(P,Q)}\right]PQ .
\end{aligned}
    \label{eq_commutator}
\end{equation}
Two Pauli strings thus either commute, when $s(P,Q)$ is even, or anticommute, when it is odd.